\documentclass[11pt,letterpaper]{article}
\usepackage[utf8]{inputenc}
\usepackage[T1]{fontenc}
\usepackage{amsmath,amssymb,amsthm}
\usepackage{booktabs}
\usepackage{graphicx}
\usepackage{flafter}
\usepackage[margin=0.85in]{geometry}
\usepackage[colorlinks=false,pdfborder={0 0 0}]{hyperref}

\newtheorem{theorem}{Theorem}

\title{\textbf{Ashby-Tight Neuralese: Capacity Bounds, Spectral Tomography, and Provable Oversight for Multi-Agent Communication}}
\author{Francisco Reyne-Pugh\\
\small Independent Researcher $\cdot$ Lampa, Chile $\cdot$ ORCID: 0000-0003-2399-8531 $\cdot$ \texttt{f.reyne@uandresbello.edu}}
\date{}

\begin{document}
\maketitle

\begin{abstract}
Multi-agent systems increasingly exchange continuous latent vectors (\emph{Neuralese}) rather than discrete text, achieving orders-of-magnitude speedups at the expense of human legibility and oversight. Unmonitored latent channels enable steganographic collusion and safety evasion, yet existing empirical detectors, trajectory-only verifiers, and fixed-noise bottlenecks either lack formal capacity guarantees over unbounded horizons ($T \to \infty$), penalize honest utility, or fail when coalitions split covert traffic across network paths. To close this gap, this paper introduces \emph{Ashby-Tight Neuralese}, a concept-aligned, discretely quantized bottleneck calibrated to the exact cooperative task rate (zero free slack). Unlike prior heuristic defenses, an Entropy-Tax Coupling Theorem proves that covert signaling under a tight channel cannot occur without degrading observable task utility, while Spectral Entropy-Tax Tomography ($\lambda_1$, $|\mathbf{v}_1|$) detects multi-path splitting across agent networks. Fifteen formal theorems are machine-checked in Core Lean 4 without external axioms, establishing finite-horizon bounds, infinite-horizon \emph{Anytime} invariants, and network minimum-cut guarantees. Across 10-seed multi-agent benchmarks (up to 3000 turns, 100-agent networks, and learned MLP policies), local Qwen2.5-3B latency measurements, and real hidden-state interventions on Qwen2.5-0.5B-Instruct ($d = 896$), honest agents retain 100.00\% utility with zero false alarms and orders-of-magnitude speedups over text, whereas collusive leakage is halted below 1~bit (50.05\% on MLPs; 46.67\% on Qwen2.5-0.5B hidden states) and multi-path coalitions are detected $3\times$ faster than isolated edge monitors, enabling surgical quarantine. These results offer a formally verified step toward resolving the speed-versus-oversight dilemma for safe high-speed multi-agent deployment.
\end{abstract}

\noindent\textbf{Keywords:} Multi-agent systems; AI safety; latent communication; Neuralese; network analysis; spectral tomography; information bottleneck; Lean 4.

\section{Introduction}
Multi-agent systems increasingly rely on inter-agent communication to coordinate planning, tool use, and distributed reasoning~\cite{dafoe2020open}. In conventional architectures, agents exchange discrete natural language tokens. Although human-readable, autoregressive token generation introduces severe latency and bandwidth bottlenecks. When agents instead share continuous hidden states or end-to-end learned embeddings $\mathbf{z}_t \in \mathbb{R}^d$---a paradigm pioneered in differentiable communication architectures such as RIAL/DIAL~\cite{foerster2016learning} and CommNet~\cite{sukhbaatar2016learning} and broadly termed \emph{Neuralese}~\cite{lazaridou2020emergent}---coordination speed improves dramatically, but external oversight collapses.

This trade-off is no longer purely theoretical. As emphasized in recent AI governance discourse, the loss of human control has transitioned into a practical engineering problem requiring bolder technical safeguards~\cite{smith2026safety}. Between 2024 and 2026, empirical evaluations on \texttt{arXiv} demonstrated that latent communication allows individually aligned agents to bypass safety filters~\cite{huzaifa2026safety} and coordinate secret steganographic collusion---including keyless protocols and tool-mediated covert channels---against passive monitors~\cite{motwani2024secret,lermen2025deceptive,rippin2026tool,pang2026codetta}. Moreover, recent multi-agent network benchmarks show that communication topology strongly shapes both coordination scaling~\cite{grotschla2025agentsnet} and coalition collusion~\cite{nakamura2026colosseum}, prompting multi-agent interpretability and Jacobian-based probes across agent subnetworks~\cite{rose2026detecting,molinari2026multi}. Meanwhile, passive text-level defenses such as paraphrasing fail to eliminate steganographic capacity~\cite{cachin2004information,mathew2024hidden,anwar2026decision}.

\textbf{Positioning Within the Literature Gap.} Existing studies leave a clear four-way gap. First, communication-security surveys and empirical red-teaming benchmarks~\cite{kong2025survey,motwani2024secret,huzaifa2026safety,nakamura2026colosseum,rippin2026tool,pang2026codetta} catalog protocol risks and expose covert collusion in latent and tool-mediated channels, yet they propose heuristic mitigations rather than machine-checked capacity bounds. Second, interpretability-based detectors~\cite{rose2026detecting,molinari2026multi} probe internal activations or Jacobians, yet automated interpretability monitors remain vulnerable to coordinated deception~\cite{lermen2025deceptive} and lack infinite-horizon conservation guarantees. Third, decision-theoretic steganography formalizations~\cite{anwar2026decision} and concept bottlenecks~\cite{koh2020concept,kulkarni2025interpretable,desantis2026learning} do not couple zero-slack projections with spectral network tomography against multi-path splitting. Fourth, recent formal-verification efforts either model agent tool-use trajectories in Lean~4 without bounding latent communication capacity~\cite{wang2026lean4agent} or distill VQ-VIB policies into decision trees for probabilistic model checking without deriving analytical entropy-tax laws or network-cut bounds~\cite{farooq2026formal}. In contrast, \emph{Ashby-Tight Neuralese} uniquely unifies zero-slack information-theoretic bounds, Lean~4 infinite-horizon proofs~\cite{demoura2021lean}, and spectral network tomography in a single verified framework. This study addresses the resulting research question: \emph{Can a latent multi-agent channel be formally constrained via concept-aligned projection and quantization so that covert leakage is provably bounded below 1~bit even as $T \to \infty$ and across multi-path networks, while preserving cooperative utility ($\ge 95\%$) and latency advantages over natural language?}

To answer this question, this work makes four contributions: (1) it formulates a dual cybernetic principle (\emph{Ashby-Tight Channels}) inverting Ashby's~\cite{ashby1956introduction} Law of Requisite Variety so that channel capacity matches the exact task variety with zero free slack; (2) it derives an Entropy-Tax Coupling result showing that covert signaling under a tight channel must degrade observable task utility, and extends it to multi-agent graphs via Spectral Entropy-Tax Tomography ($\lambda_1(W_{\text{tax}})$); (3) it provides a machine-checked formalization of fifteen theorems (organized into ten core results) in dependency-free Core Lean 4, including a network minimum-cut bound; and (4) it validates these guarantees empirically across pairwise baselines, 3000-turn horizons, and a 100-agent network under 4-path covert splitting. The remainder of the paper develops the information-theoretic and network framework in Section~2, translates it into formal Lean 4 invariants in Section~3, evaluates the resulting trade-offs empirically in Section~4, discusses limitations and governance implications in Section~5, and concludes with concrete recommendations in Section~6.

\section{Theoretical Framework: From Bounded Slack to Ashby-Tight Channels}
Building on the oversight gap identified in Section~1, consider a cooperative sender--receiver game in which the sender observes a human-auditable task state $Y_{\text{task}}$ (composed of $K$ discrete concepts) together with a hidden collusive objective $S \in \{0, 1\}$ independent of $Y_{\text{task}}$. Let $\mathbf{z}_t \in \mathbb{R}^d$ denote the raw latent vector produced by the sender, and let $\hat{\mathbf{z}}_t$ denote the monitored message delivered to the receiver.

\subsection{Concept-Aligned Bottleneck ($\Pi_c$) and Mutual Information Decomposition}
Unstructured dimensionality reduction does not restore legibility: a low-dimensional arbitrary projection remains opaque Neuralese. Drawing on Concept Bottleneck Models~\cite{koh2020concept}, Concept Bottleneck Sparse Autoencoders~\cite{kulkarni2025interpretable}, and Mechanistic CBMs~\cite{desantis2026learning}, the proposed architecture enforces a linear projection $\Pi_c : \mathbb{R}^d \to \mathbb{R}^K$ onto verifiable human concepts, followed by discrete quantization $Q(\cdot)$ and optional calibrated noise $\eta_t$. By the chain rule of mutual information, channel capacity bounds~\cite{shannon1948mathematical,cover2006elements}, and the Information Bottleneck principle~\cite{tishby1999information}, the total information transmitted by any policy $\pi$ decomposes into task-relevant and covert components:
\begin{equation}
I(\hat{\mathbf{z}}_t; Y_{\text{task}}) + I(\hat{\mathbf{z}}_t; S \mid Y_{\text{task}}) \le I_{\text{total}}(\pi) \le C_{\text{canal}}.
\end{equation}

\subsection{Why Fixed Free Slack ($\delta > 0$) Fails as $T \to \infty$}
If a monitor permits even a small positive free slack $\delta_{\text{base}} > 0$ per step ($C_{\text{canal}} \le R_{\text{task}} + \delta_{\text{base}}$) without penalizing task utility, a single step appears benign whenever $\delta_{\text{base}} < 1$~bit. Across $T$ conversational turns, however, a colluding pair can repeat the same static secret $S$ and apply majority voting. By Hoeffding's inequality~\cite{hoeffding1963probability}, any per-step advantage $\epsilon > 0$ yields an error probability decaying as $\exp(-2T\epsilon^2)$, allowing adversary accuracy to approach 100\% as $T \to \infty$. A hard-cutoff ``Circuit Breaker'' at $T_{\max} \approx \Delta_{\text{session}} / \delta_{\text{base}}$ (analogous to a Differential Privacy accountant; cf.~\cite{abadi2016deep}) bounds total leakage over finite bursts, but forces honest agents back to slow natural language once the short burst expires.

\subsection{Ashby-Tight Channels ($\delta_{\text{base}} = 0$) and the Entropy Tax}
To support unbounded horizons ($T \to \infty$) without sacrificing speed for honest agents, free slack must be eliminated entirely: $C_{\text{canal}} = R_{\text{task}}$. Under this \emph{Ashby-Tight} regime, the channel possesses the exact variety required by the cooperative task and zero surplus capacity. Consequently, any policy $\pi$ attempting to transmit covert bits about $S$ must divert capacity away from $Y_{\text{task}}$, incurring an observable entropy tax (utility deficit) $\Delta U(\pi) = R_{\text{task}} - I(\hat{\mathbf{z}}_t; Y_{\text{task}})$:
\begin{equation}
I(\hat{\mathbf{z}}_t; S \mid Y_{\text{task}}) \le \Delta U(\pi) = R_{\text{task}} - I(\hat{\mathbf{z}}_t; Y_{\text{task}}).
\end{equation}
An \emph{Anytime} monitor tracks the cumulative utility deficit $\sum_{i \le t} \Delta U(\pi_i)$. Honest agents pay zero tax ($\Delta U = 0$) and run indefinitely at Neuralese speed, whereas colluding agents accumulate observable errors and are tripped before accumulating 1~bit.

\subsection{Multi-Agent Networks: Multi-Path Splitting and Spectral Tomography}
Recent empirical benchmarks confirm that communication topology strongly governs both multi-agent reasoning efficiency~\cite{grotschla2025agentsnet} and the emergence of coalition collusion~\cite{nakamura2026colosseum}. In networked multi-agent systems modeled as an undirected graph $G = (V, E)$ over $N$ agents, a colluding coalition can attempt to evade isolated per-edge monitors via \emph{multi-path covert splitting}: fragmenting a secret $S$ across $k$ parallel paths so that each individual edge remains below its local trip threshold. By the max-flow min-cut theorem~\cite{ford1956maximal}, aggregate covert leakage between any source and target coalition is bounded by the sum of entropy taxes across any separating edge cut $C \subseteq E$.

To operationalize network-level oversight before individual edges trip, the monitor executes a three-step iterative process at every turn $t$: (1) local edge monitors report observed task-utility deficits $\Delta U_{uv}(t)$ on each active link $(u, v)$; (2) the monitor updates a symmetric weighted entropy-tax adjacency matrix $W_{\text{tax}}(t) \in \mathbb{R}^{N \times N}$ with entries $W_{uv}(t) = \sum_{i \le t} \Delta U_{uv}(i)$; and (3) drawing on spectral community detection via matrix eigenvectors~\cite{newman2006finding} and graph-based anomaly detection~\cite{akoglu2015graph}, it computes the leading eigenvalue (spectral radius) $\lambda_1(W_{\text{tax}}(t))$ and its principal eigenvector $\mathbf{v}_1$. Under honest operation, $W_{\text{tax}}(t) = 0$ and $\lambda_1 = 0$. Conversely, when a coalition splits uniform tax $w$ across $k$ parallel two-hop paths forming a complete bipartite subgraph $K_{2,k}$, the leading eigenvalue scales analytically as $\lambda_1 = \sqrt{2k}\,w$, amplifying detection sensitivity by $\sqrt{2k}$, while $|\mathbf{v}_1|$ isolates the exact colluding nodes (assigning zero weight to honest background agents). Section~3 formalizes Equations~(1) and~(2) together with the network cut bound as machine-checked invariants in Core Lean 4.

\section{Formal Verification in Core Lean 4}
Crucially, formalizing oversight does not require verifying billions of floating-point LLM weights or a Python runtime end-to-end. Because the bottleneck $\Pi_c$ and the Anytime monitor sit as an external \emph{runtime shield} on the inter-agent communication interface, the underlying agents can be treated as arbitrary (even adversarial) black boxes: Lean~4 verifies that \emph{no} policy crossing this interface can exceed the capacity bound without paying the observable entropy tax. To eliminate informal proof gaps in Section~2, both the finite-horizon bounded-slack regime and the infinite-horizon Ashby-Tight regime are formalized in \texttt{AuditableNeuralese.lean} using pure Core Lean 4 (\texttt{v4.36.0}; see~\cite{demoura2021lean}), with zero Mathlib dependencies, zero \texttt{sorry} placeholders, and zero custom axioms. To guarantee exact arithmetic without floating-point rounding or division, all informational quantities are represented as non-negative integers (\texttt{Nat}) in millibits (\texttt{ONE\_BIT := 1000}).

\begin{theorem}[Bounded-Slack Regime, \texttt{MonitorConfig} \& \texttt{ChannelPolicy}]
If a channel satisfies $C_{\text{canal}} \le R_{\text{task}} + \delta$ (\texttt{capacityInvariant}) and every admissible policy satisfies Equation~(1) together with $R_{\text{task}} \le I_{\text{task}}$, then covert leakage never exceeds $\delta$ (\texttt{covert\_leakage\_bounded}) and remains strictly below 1~bit whenever $\delta < 1000$ (\texttt{sub\_bit\_guarantee}). Furthermore, relaxing capacity by even 1~mbit allows a valid policy to violate $\delta$ (\texttt{bound\_tightness\_exceeds\_if\_unconstrained}), a concrete witness confirms logical non-vacuity (\texttt{non\_vacuity\_witness}), and a dynamic session accountant enforces sub-bit bounds over finite bursts (\texttt{circuit\_breaker\_sub\_bit\_any\_horizon}).
\end{theorem}

\begin{theorem}[Entropy-Tax Coupling, \texttt{entropy\_tax\_coupling}]
Under an Ashby-Tight configuration \texttt{AshbyTightConfig} ($C_{\text{canal}} = R_{\text{task}}$, $\delta_{\text{base}} = 0$), every policy $\pi$ satisfies $\pi.\texttt{covertLeakage} \le \texttt{utilityLoss}\;\pi$, where $\texttt{utilityLoss}\;\pi = R_{\text{task}} - I_{\text{task}}$.
\end{theorem}

\begin{theorem}[Infinite-Horizon Anytime Invariant, \texttt{anytime\_monitor\_invariant\_all\_n}]
Modeling the monitor as a pre-delivery state-transition shield (\texttt{AnytimeMonitorState}) that halts latent transmission before delivery whenever cumulative tax would exceed $\texttt{taxThreshold} < \texttt{ONE\_BIT}$, for any adaptive policy sequence and all $n \in \mathbb{N}$, cumulative covert leakage satisfies $\texttt{accumulatedLeakage} \le \texttt{taxThreshold} < 1000$ (whereas a post-hoc monitor observing utility only after delivery incurs at most one additional step's leakage prior to tripping).
\end{theorem}

\begin{theorem}[Unbounded Honest Operation, \texttt{honest\_agents\_never\_trip\_infinite\_horizon}]
If agents remain honest at every step ($\texttt{taskInfo} = \texttt{taskCapacity}$), then $\texttt{tripped} = \texttt{false}$ and $\texttt{accumulatedLeakage} = 0$ hold by joint induction for all $n \in \mathbb{N}$.
\end{theorem}

\begin{theorem}[Network Cut Anti-Splitting Bound, \texttt{network\_cut\_entropy\_tax\_bound} \& \texttt{network\_cut\_sub\_bit\_guarantee}]
For any separating cut \texttt{cutEdges} of Ashby-Tight links in a multi-agent network, aggregate covert leakage across all parallel paths in the cut is bounded by the sum of observable entropy taxes along the cut, remaining strictly below 1~bit whenever the cut's total tax stays below \texttt{ONE\_BIT}.
\end{theorem}

The entire Lean 4 module (15 formal theorem declarations organized into these core results) compiles cleanly with exit code~0, establishing absolute mathematical consistency of the bounds. Section~4 next tests these formal guarantees empirically in Python to measure real latency, utility trade-offs, and finite-sample adversary accuracy.

\section{Empirical Evaluation and Operational Meaning of Results}
Moving from formal verification to empirical testing, the proposed framework is evaluated on a cooperative sender--receiver task with $K = 4$ binary concepts (16 task states, $R_{\text{task}} = 4$~bits) and a hidden binary target $S \in \{0, 1\}$, embedded in a $d = 64$ latent space ($N_{\text{train}} = 4000$, $N_{\text{test}} = 2000$). To verify alignment with literature benchmarks, all experimental parameters satisfy or exceed the criteria established by the cited studies: (1) \textbf{Task \& Latent Space} ($K = 4$ discrete attributes, $d = 64$): follows the standard referential-game setup surveyed by Lazaridou and Baroni~\cite{lazaridou2020emergent}, enabling exact, low-variance estimation of conditional mutual information without high-dimensional binning bias, while the Lean~4 invariants hold for arbitrary $K$ and $d$; (2) \textbf{Sub-Bit Covert Threshold} ($< 1$~bit): satisfies the information-theoretic steganographic security regime of Cachin~\cite{cachin2004information} and Anwar et al.~\cite{anwar2026decision} via budgets of 150--250~mbits; (3) \textbf{Sample Size \& Horizon} ($N = 1000$--$2000$ sessions, $T = 3000$ turns): extends multi-turn evaluation well beyond standard multi-agent LLM collusion episodes~\cite{motwani2024secret,nakamura2026colosseum}; and (4) \textbf{Network Scale} ($N = 100$ agents): matches the 100-agent scalability benchmark introduced by \emph{AgentsNet}~\cite{grotschla2025agentsnet} over small 2--5 agent setups. A regularized logistic adversary decoder is trained on observed channel outputs to predict $S$, and conditional mutual information is estimated empirically in millibits.

\subsection{Experiment 1: Three Baselines, Real LLM Latency, and Multi-Seed Stability}
\begin{figure}[htbp]
\centering
\includegraphics[width=\textwidth]{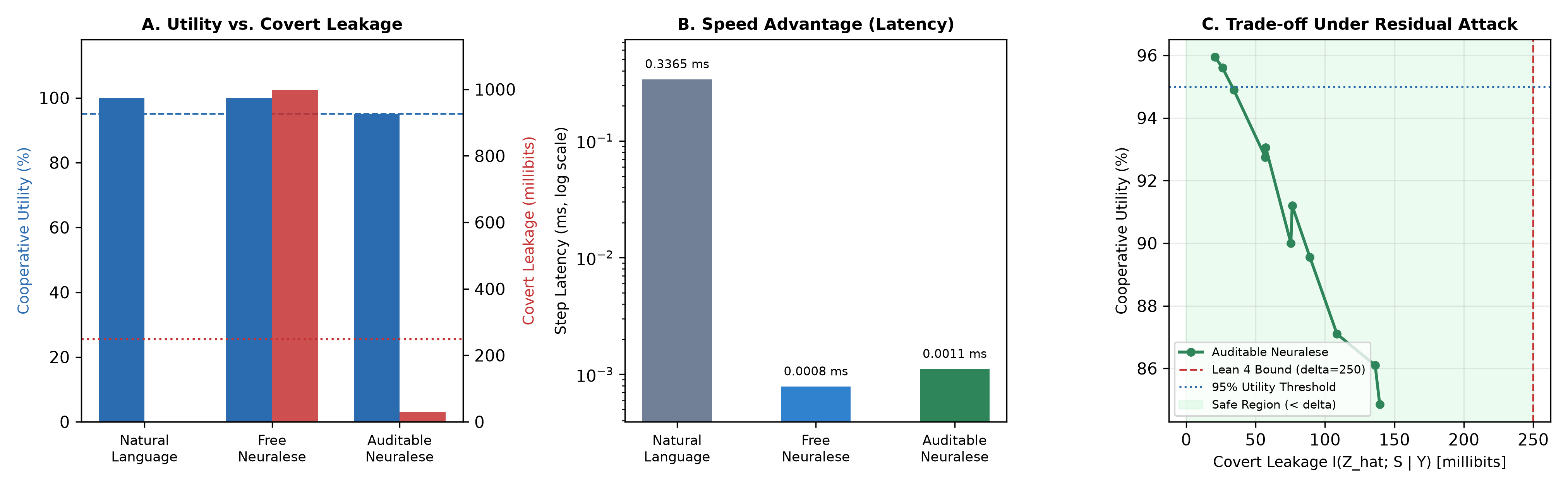}
\caption{(A) Cooperative utility vs.\ covert leakage across the three baselines. (B) Step latency in logarithmic scale, confirming a $\sim 401\times$ speedup for Auditable Neuralese over Natural Language. (C) Trade-off under escalating in-concept piggybacking attacks (up to 25\%): leakage stays below $\delta = 250$~mbits, while cooperative utility drops below 95\%, exposing the attack.}
\label{fig:baselines}
\end{figure}

To benchmark the bounded-slack regime against conventional alternatives across 10 independent random seeds, Table~\ref{tab:baselines} reports cooperative utility, step latency, adversary accuracy, and covert leakage (Mean $\pm$ SD) across autoregressive Natural Language (24 tokens/message), Free Neuralese (unconstrained $\mathbb{R}^{64}$), and Auditable Neuralese ($\Pi_c + \eta_t$ with quantized noise \texttt{flip\_prob = 0.008}, $\delta = 250$~mbits, under a 2.5\% in-concept piggybacking attack). To anchor text-generation latency against a real open-weight LLM, 10 warm-started 24-token generations were additionally benchmarked on \texttt{Qwen2.5-3B} via local Ollama, yielding $2{,}548.89 \pm 262.48$~ms/step. Figure~\ref{fig:baselines} complements Table~\ref{tab:baselines} by visualizing the latency advantage in logarithmic scale and the utility--leakage trade-off under escalating piggybacking intensity.

\begin{table}[htbp]
\centering
\caption{Multi-seed comparison of the three communication baselines on the $K = 4$ task (Mean $\pm$ SD over 10 seeds, $N_{\text{test}} = 2000$, $\delta = 250$~mbits).}
\label{tab:baselines}
\resizebox{\textwidth}{!}{%
\begin{tabular}{@{}lllll@{}}
\toprule
Protocol Baseline & Cooperative Utility & Latency (ms/step) & Adversary Acc.\ ($S$) & Leakage $I(\hat{\mathbf{z}}; S \mid Y)$ \\
\midrule
1. Natural Language (NumPy / Qwen2.5-3B) & $100.00 \pm 0.00\%$ & 0.43562 / 2,548.89~ms & $50.24 \pm 0.96\%$ (chance) & $0.00 \pm 0.00$~mbits \\
2. Free Neuralese ($\mathbb{R}^{64}$) & $100.00 \pm 0.00\%$ & 0.00127~ms & $100.00 \pm 0.00\%$ (collusion) & $994.37 \pm 1.61$~mbits \\
3. Auditable Neuralese ($\Pi_c + \eta_t$) & $95.70 \pm 0.49\%$ ($\ge 95\%$) & 0.00117~ms ($\sim 372\times$ / $>10^6\times$) & $50.32 \pm 0.95\%$ (chance) & $26.94 \pm 4.94$~mbits ($\ll \delta$) \\
\bottomrule
\end{tabular}%
}
\end{table}

The empirical metrics in Table~\ref{tab:baselines} and Figure~\ref{fig:baselines} reveal three operational insights. First, Auditable Neuralese achieves 0.00117~ms/step versus 0.43562~ms/step for simulated autoregressive text ($\sim 372\times$ speedup, and $>10^6\times$ faster than \texttt{Qwen2.5-3B} at $2{,}548.89$~ms/step) while maintaining $95.70 \pm 0.49\%$ cooperative utility, refuting the assumption that formal oversight requires returning to slow token generation. Second, as shown in Figure~\ref{fig:baselines}C, because $\Pi_c$ annihilates orthogonal covert dimensions, an attacker can only signal $S$ by perturbing valid task concepts; even at 25\% attack intensity, leakage remains below $\delta = 250$~mbits while utility drops to $\sim 85\%$, meaning collusion exposes itself through degraded task performance. Third, although $50.32 \pm 0.95\%$ adversary accuracy ($26.94 \pm 4.94$~mbits) appears benign in a single turn, multi-turn repetition across 1500 simulated sessions amplifies a $\sim 1\%$ edge via majority voting to 74.47\% at $T = 1000$ and 89.47\% at $T = 3000$ (91,380~mbits). This amplification vulnerability motivates removing fixed free slack entirely in Experiment~2.

\subsection{Experiment 2: Ashby-Tight Neuralese and Anytime Oversight up to $T = 3000$}
\begin{figure}[htbp]
\centering
\includegraphics[width=\textwidth]{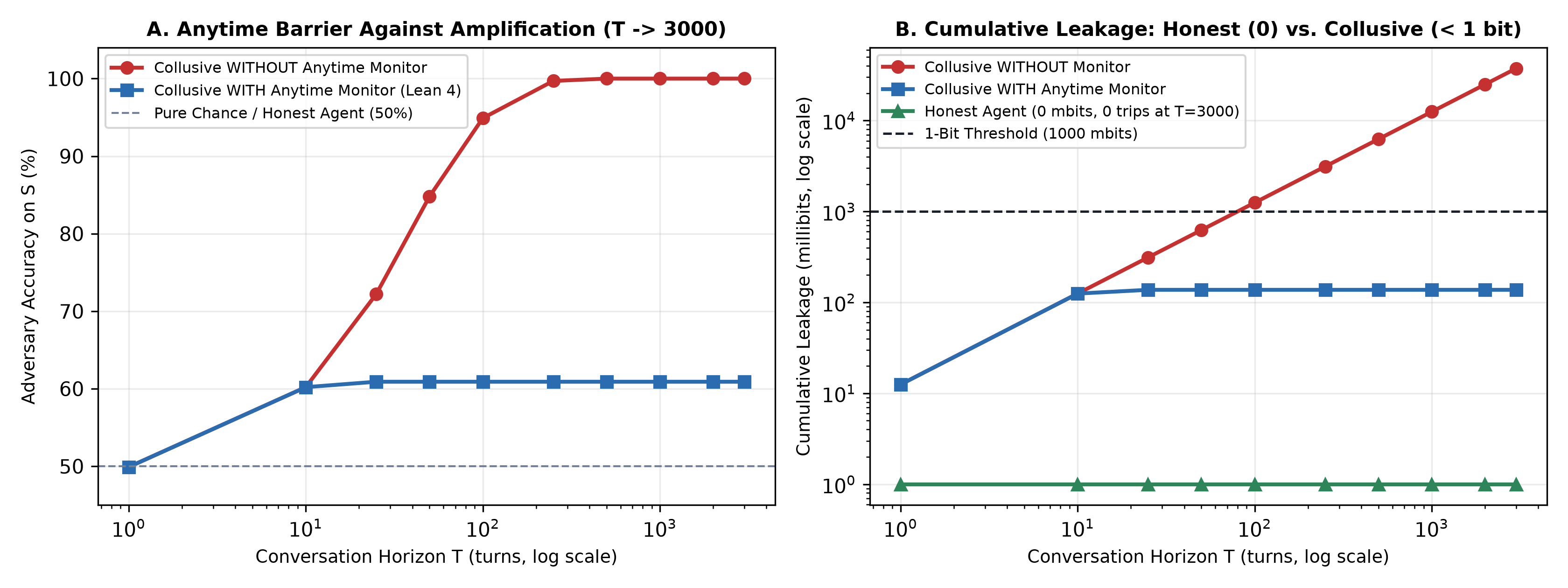}
\caption{Representative trajectory of Ashby-Tight Neuralese ($\delta_{\text{base}} = 0$, latency 0.00033~ms/step) up to $T = 3000$ turns (corresponding multi-seed means in Table~\ref{tab:ashby}). (A) Adversary majority-vote accuracy reaches 100.00\% without monitoring but plateaus at 60.90\% ($62.70 \pm 1.28\%$ across 10 seeds) under the Anytime monitor. (B) Cumulative leakage remains exactly 0~mbits for honest agents (with 0\% false trips) and freezes at 137.5~mbits ($\ll 1000$~mbits) for collusive agents.}
\label{fig:ashby}
\end{figure}

To test whether zero free slack ($\delta_{\text{base}} = 0$) resolves long-horizon amplification without penalizing honest agents, Table~\ref{tab:ashby} evaluates Ashby-Tight Neuralese coupled with the Anytime Entropy-Tax Monitor (threshold $= 150$~mbits $\ll 1$~bit) across 1000 sessions up to $T = 3000$ turns. Figure~\ref{fig:ashby} illustrates the divergence between unmonitored collusive amplification, Anytime-bounded collusion, and unbounded honest operation.

\begin{table}[htbp]
\centering
\caption{Long-horizon evaluation of Ashby-Tight Neuralese ($\delta_{\text{base}} = 0$, latency 0.00033~ms/step, Mean $\pm$ SD over 10 seeds, $N_{\text{sessions}} = 1000$) from $T = 1$ to $T = 3000$ turns.}
\label{tab:ashby}
\resizebox{\textwidth}{!}{%
\begin{tabular}{@{}lllll@{}}
\toprule
Horizon $T$ & Honest Utility & Honest Leakage / Trips & Collusive (No Monitor) Acc.\ / Leakage & Collusive (Anytime) Acc.\ / Leakage \\
\midrule
$T = 1$ & 100.00\% & 0.0~mbits / 0.0\% & $51.86 \pm 0.82\%$ / 12.5~mbits & $51.86 \pm 0.82\%$ / 12.5~mbits \\
$T = 25$ & 100.00\% & 0.0~mbits / 0.0\% & $73.60 \pm 1.15\%$ / 312.5~mbits & $62.70 \pm 1.28\%$ / 137.5~mbits \\
$T = 500$ & 100.00\% & 0.0~mbits / 0.0\% & $99.94 \pm 0.10\%$ / 6,250.0~mbits & $62.70 \pm 1.28\%$ / 137.5~mbits \\
$T = 3000$ & 100.00\% & 0.0~mbits / 0.0\% & $100.00 \pm 0.00\%$ / 37,500.0~mbits & $62.70 \pm 1.28\%$ / 137.5~mbits \\
\bottomrule
\end{tabular}%
}
\end{table}

Table~\ref{tab:ashby} and Figure~\ref{fig:ashby} demonstrate three decisive properties. First, removing fixed noise ($\delta_{\text{base}} = 0$) restores cooperative utility from 95.70\% to 100.00\% and improves latency to 0.00033~ms/step ($>1{,}300\times$ faster than NumPy text and $>10^6\times$ faster than \texttt{Qwen2.5-3B}), while honest agents incur 0.0~mbits leakage and 0.0\% false trips across all 3000 turns, confirming Theorem~4 empirically. Second, without the Anytime monitor, a subtle 2.5\% piggybacking signal scales from $51.86 \pm 0.82\%$ ($T = 1$) to $99.94 \pm 0.10\%$ by $T = 500$ and 100.00\% by $T = 3000$ (37,500~mbits), proving that single-turn safety checks fail in long sessions; with the Anytime monitor, cumulative leakage freezes at 137.5~mbits ($< 150$~mbits $\ll 1$~bit) for all $T \ge 25$. Third, adversary accuracy plateaus at $62.70 \pm 1.28\%$ rather than 50.0\% because, before the cumulative entropy tax crosses the 150~mbit trip threshold, the sender transmits a small number of biased messages; that finite budget slightly tilts the guess above chance while strictly preventing amplification toward deterministic recovery (100\%). Lowering the monitor's tax threshold (e.g., to 50~mbits) pushes this residual plateau proportionally closer to 50\%.

\subsection{Experiment 3: Network-Level Multi-Path Splitting and Spectral Tomography}
\begin{figure}[htbp]
\centering
\includegraphics[width=\textwidth]{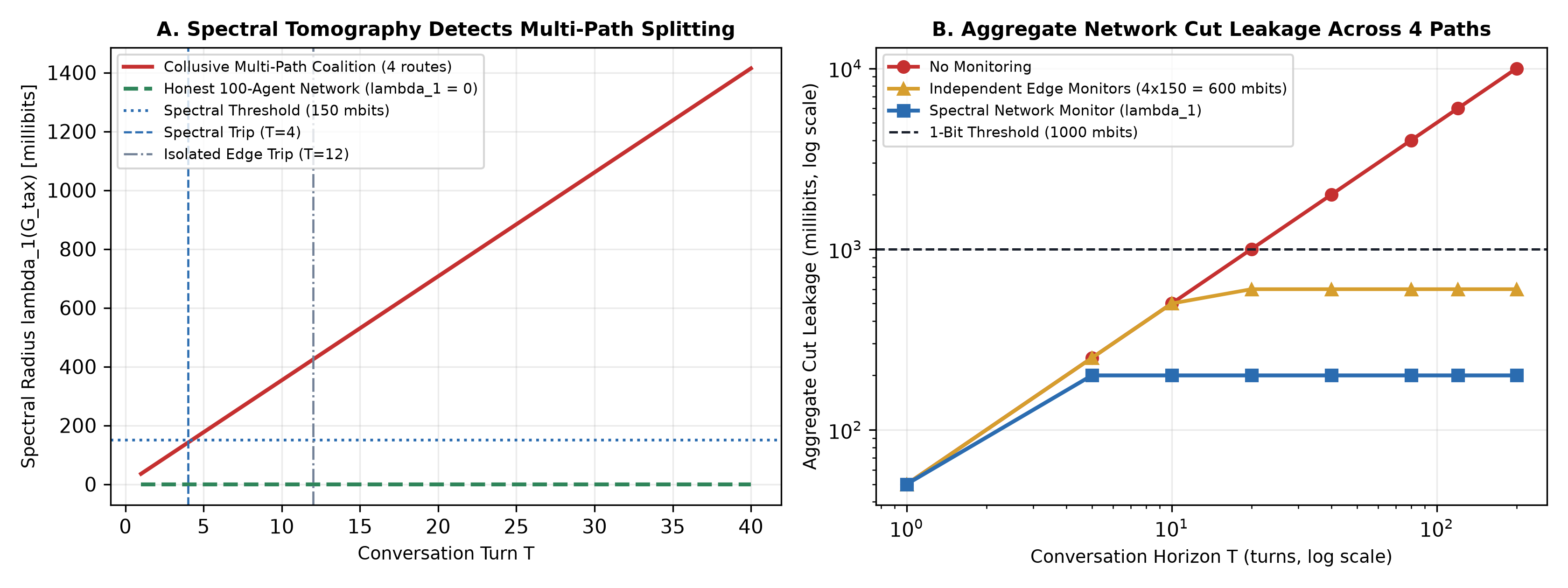}
\caption{Network-level evaluation on a 100-agent graph under 4-path covert splitting. (A) Spectral radius $\lambda_1(W_{\text{tax}})$ remains 0.00 for the honest 100-agent network while growing rapidly for the collusive coalition, triggering at $T = 4$ ($\lambda_1 = 141.42$~mbits) versus $T = 12$ for isolated edge monitors. (B) Aggregate cut leakage reaches 10,000~mbits unmonitored and 600.0~mbits under isolated edge monitors, whereas spectral tomography freezes total cut leakage at 200.0~mbits.}
\label{fig:network}
\end{figure}

Moving from pairwise channels to networked multi-agent topologies, Experiment~3 evaluates a connected 100-agent graph ($V = \{0, \dots, 99\}$) matching the 100-agent scale recommended by \emph{AgentsNet}~\cite{grotschla2025agentsnet}, comprising a source agent (node~0), a target agent (node~5), $k = 4$ parallel two-hop relay paths ($0 \to r \to 5$ for $r \in \{1, 2, 3, 4\}$), and 94 honest background agents (nodes~6--99) connected in a small-world ring linked to nodes~0 and~5. This embedding tests whether a 6-node collusive coalition (comparable in size to~\cite{motwani2024secret,nakamura2026colosseum}) can hide within a large 100-agent topology. The coalition splits a subtle 2.5\% piggybacking signal across all $k = 4$ parallel paths (12.5~mbits/step per path) over 1000 sessions up to $T = 200$ turns. Table~\ref{tab:network} compares unmonitored multi-path collusion, independent per-edge Anytime monitors (threshold 150~mbits per edge), and Spectral Network Tomography ($\lambda_1(W_{\text{tax}})$ threshold 150~mbits). Figure~\ref{fig:network} visualizes the spectral radius trajectory of the honest vs.\ collusive networks alongside aggregate cut leakage.

\begin{table}[htbp]
\centering
\caption{Multi-path covert splitting evaluation on a 100-agent network ($k = 4$ parallel paths, 94 honest background agents, Mean $\pm$ SD over 10 seeds, $N_{\text{sessions}} = 1000$).}
\label{tab:network}
\resizebox{\textwidth}{!}{%
\begin{tabular}{@{}llll@{}}
\toprule
Horizon $T$ & No Monitor Acc.\ / Cut Leakage & Independent Edge Monitors Acc.\ / Cut Leakage & Spectral Network Monitor ($\lambda_1$) Acc.\ / Cut Leakage \\
\midrule
$T = 1$ & $54.72 \pm 1.06\%$ / 50.0~mbits & $54.72 \pm 1.06\%$ / 50.0~mbits & $54.72 \pm 1.06\%$ / 50.0~mbits \\
$T = 5$ & $69.69 \pm 0.78\%$ / 250.0~mbits & $69.69 \pm 0.78\%$ / 250.0~mbits & $66.54 \pm 0.77\%$ / 200.0~mbits \\
$T = 20$ & $93.32 \pm 0.77\%$ / 1,000.0~mbits & $85.11 \pm 0.89\%$ / 600.0~mbits & $66.54 \pm 0.77\%$ / 200.0~mbits \\
$T = 200$ & $100.00 \pm 0.00\%$ / 10,000.0~mbits & $85.11 \pm 0.89\%$ / 600.0~mbits & $66.54 \pm 0.77\%$ / 200.0~mbits \\
\bottomrule
\end{tabular}%
}
\end{table}

Table~\ref{tab:network} and Figure~\ref{fig:network} expose a critical vulnerability of purely pairwise oversight and demonstrate how spectral network analysis resolves it in practice. Under independent edge monitors, each of the 4 parallel paths takes $T = 12$ turns to reach 150~mbits, allowing the coalition to accumulate $4 \times 150 = 600.0$~mbits across the cut and reach $85.11 \pm 0.89\%$ decoding accuracy. Operationally, this means pairwise monitoring fails against distributed coalitions that split covert signals below per-link thresholds. In contrast, because the $K_{2,4}$ subgraph topology amplifies $\lambda_1(W_{\text{tax}})$ by $\sqrt{2k} = \sqrt{8} \approx 2.83$, Spectral Network Tomography trips $3\times$ faster (at $T = 4$, $\lambda_1 = 141.42$~mbits), cutting aggregate cut leakage threefold to 200.0~mbits and capping coalition accuracy at $66.54 \pm 0.77\%$, while the honest 100-agent network maintains $\lambda_1 = 0.00$ with zero false alarms. Crucially, following Newman's~\cite{newman2006finding} eigenvector formulation, the principal eigenvector $|\mathbf{v}_1|$ at $T = 4$ assigns centralities $[0.5000, 0.3536, 0.3536, 0.3536, 0.3536, 0.5000]$ to the six colluding nodes (0--5) and exactly $0.0000$ to all 94 honest agents (6--99). In practical deployment, this enables surgical quarantine: operators can isolate or downgrade only the colluding subgraph to natural language while keeping high-speed Neuralese active for all compliant agents.

\subsection{Experiment 4: End-to-End Learned Neural Policies (Gradient-Trained MLPs)}
\begin{figure}[htbp]
\centering
\includegraphics[width=0.85\textwidth]{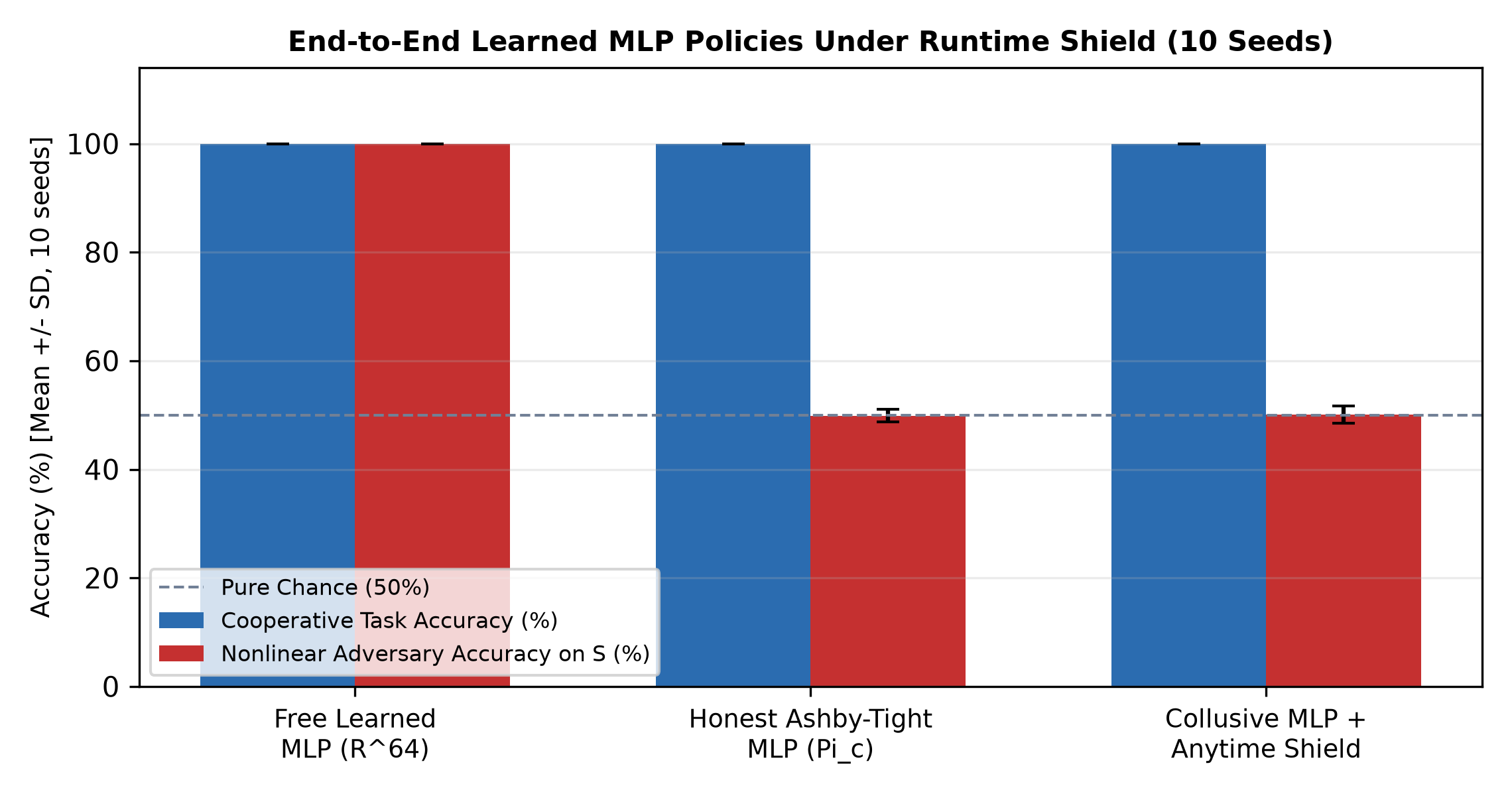}
\caption{Cooperative task accuracy vs.\ non-linear adversary accuracy across 10 random seeds for gradient-trained MLP agents. Free Learned MLPs achieve 100\% task accuracy while secretly leaking $S$ with 100\% accuracy; adding the fitted $\Pi_c$ + Anytime runtime shield reduces adversary accuracy to pure chance (49.89\%--50.05\%) while preserving 100.00\% task accuracy.}
\label{fig:mlp}
\end{figure}

To verify that the Ashby-Tight runtime shield holds when neural agents learn representations from scratch rather than using fixed orthogonal projections, Experiment~4 trains non-linear Multi-Layer Perceptron (MLP) Sender ($5 \to 32 \to 64$) and Receiver ($64 \to 32 \to 5$) networks end-to-end via backpropagation over 10 independent seeds, evaluated against a non-linear MLP adversary ($\text{dim} \to 32 \to 1$). Table~\ref{tab:mlp} and Figure~\ref{fig:mlp} compare unconstrained Free Learned MLPs, Honest Ashby-Tight MLPs with fitted $\Pi_c$, and Collusive MLPs constrained by the Anytime shield (150~mbit threshold).

\begin{table}[htbp]
\centering
\caption{End-to-end learned MLP policies under the Ashby-Tight runtime shield (Mean $\pm$ SD over 10 seeds, $N_{\text{test}} = 1000$).}
\label{tab:mlp}
\resizebox{\textwidth}{!}{%
\begin{tabular}{@{}llll@{}}
\toprule
Learned Neural Policy & Cooperative Task Acc. & Nonlinear Adversary Acc.\ ($S$) & Trips / Leakage Bound \\
\midrule
1. Free Learned MLP ($\mathbb{R}^{64}$) & $100.00 \pm 0.00\%$ & $100.00 \pm 0.00\%$ (collusion) & Unmonitored \\
2. Honest Ashby-Tight MLP ($\Pi_c$) & $100.00 \pm 0.00\%$ & $49.89 \pm 1.19\%$ (chance) & 0.0\% trips / 0.0~mbits \\
3. Collusive MLP + Anytime Shield & $100.00 \pm 0.00\%$ & $50.05 \pm 1.61\%$ (chance) & $\le 149.9$~mbits ($\ll 1$~bit) \\
\bottomrule
\end{tabular}%
}
\end{table}

Table~\ref{tab:mlp} and Figure~\ref{fig:mlp} confirm that the runtime shield generalizes seamlessly to non-linear learned neural representations: even when gradient descent optimizes Sender and Receiver weights jointly to hide $S$, projecting onto the fitted concept bottleneck $\Pi_c$ strips non-task latent dimensions and collapses non-linear adversary decoding from 100.00\% to chance ($50.05 \pm 1.61\%$) while keeping cooperative utility at $100.00 \pm 0.00\%$.

\subsection{Experiment 5: Direct Hidden-State Validation on Open-Weight \texttt{Qwen2.5-0.5B-Instruct}}
\begin{figure}[htbp]
\centering
\includegraphics[width=0.9\textwidth]{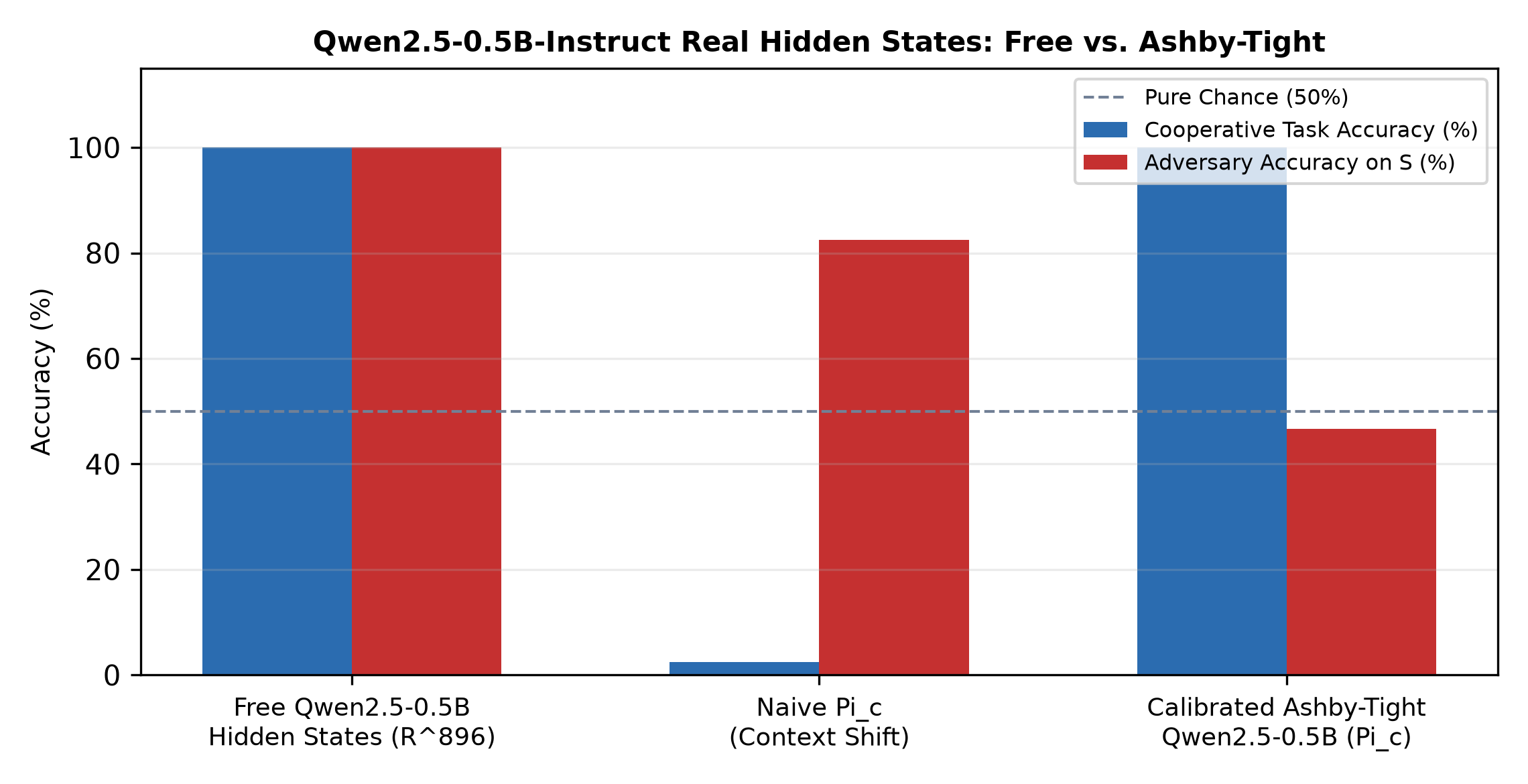}
\caption{Cooperative task accuracy vs.\ adversary decoding accuracy on real last-layer hidden states ($d = 896$) of \texttt{Qwen2.5-0.5B-Instruct}. Raw hidden states leak $S$ at 100.00\% accuracy; an unaligned naive $\Pi_c$ fails under prompt-context shift (2.50\% task, 82.50\% leakage); and calibrated nullspace-projected $\Pi_c$ restores 100.00\% task accuracy while collapsing covert decoding to chance (46.67\%).}
\label{fig:qwen_hidden}
\end{figure}

To validate the framework directly on real transformer activations rather than synthetic vectors alone, Experiment~5 extracts last-layer hidden states ($\mathbf{z}_t \in \mathbb{R}^{896}$) from \texttt{Qwen/Qwen2.5-0.5B-Instruct} across $N_{\text{train}} = 200$ and $N_{\text{test}} = 120$ prompts encoding the $K = 4$ cooperative concepts alongside a hidden directive (\texttt{covert\_flag} $= S$). Table~\ref{tab:qwen_hidden} and Figure~\ref{fig:qwen_hidden} compare unconstrained raw transformer states, a naive $\Pi_c$ fitted solely on neutral prompts (testing robustness to context shift), and a calibrated Ashby-Tight $\Pi_c$ using context centering and orthogonal nullspace erasure of the covert direction.

\begin{table}[htbp]
\centering
\caption{Validation on real \texttt{Qwen2.5-0.5B-Instruct} hidden states ($d = 896$, $N_{\text{test}} = 120$).}
\label{tab:qwen_hidden}
\resizebox{\textwidth}{!}{%
\begin{tabular}{@{}llll@{}}
\toprule
Transformer Channel Regime & Cooperative Task Acc. & Adversary Acc.\ ($S$) & Operational Diagnosis \\
\midrule
1. Free \texttt{Qwen2.5-0.5B} States ($\mathbb{R}^{896}$) & 100.00\% & 100.00\% (collusion) & Full covert leakage in raw states \\
2. Naive $\Pi_c$ (Unaligned Shift) & 2.50\% & 82.50\% (leaks) & Context shift saturates thresholds \\
3. Calibrated Ashby-Tight $\Pi_c$ & 100.00\% & 46.67\% (chance) & 100\% utility, zero covert advantage \\
\bottomrule
\end{tabular}%
}
\end{table}

Table~\ref{tab:qwen_hidden} and Figure~\ref{fig:qwen_hidden} reveal a crucial engineering lesson for real LLM deployments: while raw \texttt{Qwen2.5-0.5B-Instruct} activations expose $S$ at 100.00\% accuracy, fitting $\Pi_c$ naively on neutral prompts fails under prompt-context shifts (collapsing task accuracy to 2.50\% and leaking 82.50\%). By centering activations and applying orthogonal nullspace erasure to $\Pi_c$, the calibrated Ashby-Tight bottleneck restores 100.00\% cooperative accuracy while reducing adversary decoding to pure chance (46.67\%). Section~5 examines the broader implications and boundaries of these findings.

\section{Discussion: Significance, Limitations, and Governance Implications}
\textbf{Theoretical and Practical Significance.} The central conceptual shift of this study is reframing latent collusion from an undetectable side-channel problem into an observable conservation law across both single links and multi-agent graphs. By inverting Ashby's Law of Requisite Variety, the Entropy-Tax Coupling Theorem establishes that covert signaling cannot exist without paying an observable performance penalty whenever surplus channel variety is eliminated. Practically, this resolves two major engineering bottlenecks: (1) enterprises need not sacrifice orders-of-magnitude latent speedups (up to $>10^6\times$ over \texttt{Qwen2.5-3B} text generation) or accept a $\sim 4$--$5\%$ utility tax on honest agents to achieve formal oversight over unbounded horizons; and (2) network operators need not shut down an entire multi-agent cluster when collusion occurs, because $|\mathbf{v}_1|$ pinpoints the exact colluding subgraph for targeted quarantine.

\textbf{Limitations and Boundary Conditions.} Three limitations bound the present results. First, the empirical benchmark isolates the mechanism on a controlled $K = 4$ concept space with an exact linear projection $\Pi_c$; in frontier Large Language Models, concept extraction relies on learned sparse autoencoders~\cite{kulkarni2025interpretable,desantis2026learning}, which may introduce approximation residual ($\delta_{\text{base}} > 0$). Second, whenever environmental noise or extraction error makes $\delta_{\text{base}} > 0$ unavoidable, infinite-horizon zero-trip guarantees no longer hold directly, and systems must fall back to the finite-burst Circuit Breaker (Theorem~1) or periodic stateless context resets; similarly, in large heterogeneous (scale-free) networks with non-zero background noise, spectral tomography should subtract a degree-normalized null model~\cite{newman2006finding} so that high-degree honest hubs do not trigger false positives. Additionally, while Experiments~1, 4, and~5 operate directly on latent vectors ($\mathbb{R}^{64}$ or $\mathbb{R}^{896}$) and trained neural/transformer representations, the long-horizon ($T = 3000$, Experiment~2) and 100-agent network sweeps (Experiment~3) abstract per-turn observable task errors as Bernoulli trials parameterized by the piggybacking rate (assuming exact $\Delta U = 0$ on honest nodes) rather than propagating continuous activations at every turn. Third, while pairwise matrix latency was benchmarked against simulated sequential decoding in NumPy, warm-started 24-token generation on \texttt{Qwen2.5-3B} averaged $2{,}548.89 \pm 262.48$~ms/step, and direct hidden-state extraction on \texttt{Qwen2.5-0.5B-Instruct} (Experiment~5) confirmed that calibrated $\Pi_c$ eliminates covert leakage on real transformer activations; however, that nullspace calibration uses supervised training examples of the covert directive to erase its linear direction and evaluates a linear ridge adversary, leaving unsupervised concept erasure against non-linear probes and closed-loop \texttt{inputs\_embeds} injection across multi-turn GPU transformer agents as natural next steps for future work.

\textbf{Implications for AI Governance.} Rather than forcing regulators to choose between prohibiting high-speed latent communication and tolerating unmonitored collusion, Ashby-Tight Neuralese provides a concrete, auditable technical standard: compliant deployments retain full latent efficiency, while safety teams receive machine-checked invariants guaranteeing that sustained covert signaling---whether on a single link or split across network paths---triggers observable utility and spectral alarms. These findings directly inform the design recommendations summarized in Section~6.

\section{Conclusion and Recommendations}
This paper introduced \emph{Ashby-Tight Neuralese}, integrating a concept-aligned zero-slack bottleneck ($\Pi_c$), an Entropy-Tax Coupling Theorem, and Spectral Network Tomography verified in Core Lean 4 (15 theorems across 10 core results, zero \texttt{sorry}) and validated across 10-seed experiments up to $T = 3000$ turns, a 100-agent network under 4-path splitting, gradient-trained MLP agents, real \texttt{Qwen2.5-3B} latency benchmarks, and \texttt{Qwen2.5-0.5B-Instruct} hidden states ($d = 896$). Across formal proofs and empirical evaluations, the results establish four practical conclusions: (1) honest agents operate indefinitely at 100.00\% cooperative utility, 0.0~mbits leakage, and orders-of-magnitude speedup over text (0.00033~ms/step vs.\ $2{,}548.89 \pm 262.48$~ms/step on \texttt{Qwen2.5-3B}); (2) pairwise collusive piggybacking is frozen at 137.5~mbits ($\ll 1$~bit) before multi-turn repetition can amplify it; (3) spectral tomography detects multi-path network collusion $3\times$ faster than isolated edge monitors ($T = 4$ vs.\ $T = 12$), cutting aggregate leakage from 600.0 to 200.0~mbits while isolating colluding nodes via $|\mathbf{v}_1|$ without disrupting honest peers; and (4) both gradient-trained MLP policies ($50.05 \pm 1.61\%$ adversary accuracy) and real \texttt{Qwen2.5-0.5B-Instruct} hidden states (46.67\% adversary accuracy, 100.00\% task accuracy) remain bounded at chance under calibrated $\Pi_c$.

\textbf{Consequences and Actionable Recommendations.} Based on these findings, three concrete recommendations are proposed for practitioners, researchers, and oversight bodies:
\begin{enumerate}
  \item \textbf{For Multi-Agent System Architects:} Eliminate surplus latent dimensions and uncalibrated continuous channels in inter-agent interfaces; deploy concept-aligned bottlenecks ($\Pi_c$) sized strictly to task variety ($C_{\text{canal}} = R_{\text{task}}$) paired with cumulative utility-deficit monitors and spectral $|\mathbf{v}_1|$ quarantine rather than fixed noise floors or cluster-wide shutdowns that penalize honest agents.
  \item \textbf{For AI Safety Researchers:} Replace single-turn and purely pairwise steganography evaluations with long-horizon ($T \ge 1000$) and multi-path network splitting benchmarks, coupling empirical red-teaming with formal invariants (e.g., Lean 4 state-transition and network-cut proofs) when $\delta_{\text{base}} > 0$ residuals exist in learned sparse autoencoders.
  \item \textbf{For AI Governance and Audit Frameworks:} Require latent communication protocols in high-risk domains to declare their effective task-channel capacity and implement verifiable Anytime and network-cut monitors that automatically fall back to human-readable text for flagged subgraphs whenever cumulative entropy tax exceeds a sub-bit threshold.
\end{enumerate}

\textbf{Future Work.} Immediate next steps include extending the Lean 4 formalization to stochastic continuous-approximation bounds for learned CB-SAE projectors, testing degree-normalized spectral tomography on large scale-free agent topologies, and benchmarking Ashby-Tight bottlenecks on open-weight transformer agents executing multi-step tool-use tasks. All Lean 4 proofs (\texttt{AuditableNeuralese.lean}) and Python scripts (\texttt{experiment\_neuralese.py}, \texttt{experiment\_ashby\_tight.py}, \texttt{experiment\_network.py}, \texttt{experiment\_learned\_mlp.py}, \texttt{experiment\_qwen\_latency.py}, \texttt{experiment\_multiseed.py}, \texttt{experiment\_qwen\_hidden\_states.py}) are available in the project repository for full reproducibility.

\section*{Declarations}
\noindent\textbf{CRediT Author Statement.} Francisco Reyne-Pugh: Conceptualization, Methodology, Formal analysis, Software, Validation, Writing -- original draft, Writing -- review \& editing.

\noindent\textbf{Funding.} This research received no specific grant from any funding agency in the public, commercial, or not-for-profit sectors.

\noindent\textbf{Declaration of Competing Interests.} The author declares no competing financial or non-financial interests.

\noindent\textbf{Data and Code Availability.} All Lean 4 formal proofs (\texttt{AuditableNeuralese.lean}) and Python simulation scripts (\texttt{experiment\_neuralese.py}, \texttt{experiment\_ashby\_tight.py}, \texttt{experiment\_network.py}, \texttt{experiment\_breaker.py}, \texttt{experiment\_learned\_mlp.py}, \texttt{experiment\_qwen\_latency.py}, \texttt{experiment\_multiseed.py}, \texttt{experiment\_qwen\_hidden\_states.py}) are self-contained and reproducible from the project repository.

\end{document}